\documentclass[11pt]{article}

\usepackage[preprint]{acl}

\usepackage{times}
\usepackage{latexsym}
\usepackage[T1]{fontenc}
\usepackage[utf8]{inputenc}
\usepackage{microtype}
\usepackage{inconsolata}
\usepackage{amsmath,amssymb}
\usepackage{booktabs}
\usepackage{multirow}
\usepackage{graphicx}
\usepackage{algorithm}
\usepackage{algpseudocode}

\title{\textsc{OrdersLab}: Proactive and Self-Evolving LLM Agents for Long-Horizon Social Evolution}

\author{
  Xian Gao\textsuperscript{1}\thanks{\hspace{0.25em}Equal contribution.}, 
Ying Zhang\textsuperscript{2}\footnotemark[1] \\
  \textsuperscript{1}\small{School of Integrated Circuits (School of Information Science and Electronic Engineering),
  Shanghai Jiao Tong University} \\
  \textsuperscript{2}\small{School of Media and Communication, Shanghai Jiao Tong University}
}

\begin{document}
\maketitle

\begin{abstract}
Large language model (LLM) multi-agent simulations enable computational study of emergent norms, division of labor, and spontaneous order, yet existing sandboxes stall over long horizons due to reactive loops, confounded memories, and text-only evaluation. We introduce \textsc{OrdersLab}, a multi-generational social evolution framework inside an institutionally sparse world combining a continuous local-priority \textbf{Proactive Drive}, a \textbf{Strategy Playbook} using recency-weighted additive ridge ALS and residual UCB pruning, and a physical-event-gated five-stage \textsc{OrderObserver}. This testbed supports controlled computational tests of Hayek's dispersed-knowledge and selection coupling alongside the Olson--Ostrom public-goods threshold. On a 50-seed confounded benchmark, ALS lifts strategy rank recovery from $-0.585$ to $+0.798$ while UCB retires $97.0\%$ of weak tactics. Against three reproduced sandboxes on log-derived metrics, \textsc{OrdersLab} leads in action breadth (48--49 types) and division of labor (JSD $0.332$--$0.367$). Across eight 100-round worlds and a $2 \times 2$ factorial intervention, proactive self-evolution sustains Stage-5 order and partner exit, local visibility crosses Olson's free-riding threshold to elicit non-coercive commons repairs, and dispersed local knowledge drives held-out transfer with positive selection synergy ($\beta_{K \times S} = +0.0614$).
\end{abstract}

\section{Introduction}
\label{sec:intro}

Large language model (LLM) agents let researchers observe how decentralized individuals generate division of labor, reciprocity, and social order from local interaction \citep{park2023generative,piatti2024cooperate,vallinder2025cultural}. Turning these simulations into reliable testbeds for long-horizon social evolution requires solving three structural gaps in current platforms. First, reactive agents settle into repetitive routines once prompts stop supplying novel tasks, because they lack an endogenous agenda responsive to local scarcity and disturbance. Second, verbal reflection and raw outcome averages fail at credit assignment in multi-agent societies, where shifting seasons and heterogeneous partners heavily confound whether a tactic actually worked. Third, evaluations that score norms from dialogue text or LLM self-reports routinely mistake polite rhetoric for materialized institutions \citep{larooij2025validation}.

Classical institutional theory identifies the exact mechanisms a social evolution testbed must expose. \citet{hayek1945use,hayek1988fatal} argues that complex order grows out of dispersed local knowledge and trial-and-error adaptation rather than central design; \citet{olson1965logic} and \citet{ostrom1990governing} pinpoint why pure voluntarism underprovides shared goods and how local observability unlocks non-coercive stewardship; and \citet{hirschman1970exit} shows how voice and partner exit discipline exchange without central authority. Studying these mechanisms computationally demands agents that prioritize local pressures autonomously, isolate tactic efficacy from ecological and partner noise, and face an evaluation protocol that credits order only when physical world states confirm it.

We present \textsc{OrdersLab}, a multi-generational social evolution framework built on three tightly coupled contributions:
\begin{enumerate}
    \item \textbf{Proactive and Self-Evolving Agent Cognition.} Each agent pairs a continuous \emph{Proactive Drive} (ranking local deprivation, routine staleness, private goals, and shock alerts into a per-round priority agenda) with a \emph{Strategy Playbook} that fits recency-weighted additive ridge ALS to separate tactic effects from context and partner baselines, permanently retiring weak tactics via residual UCB bounds.
    \item \textbf{Institutionally Sparse Multi-Generational Sandbox.} Agents inhabit a spatial 2D settlement with radius-3 visibility, seasonal shocks, bilateral bargaining and deferred credit, decaying public facilities, and biological aging and reproduction, initialized with zero written rulebooks, zero fixed prices, zero voting protocols, and zero central enforcers.
    \item \textbf{Physical-Event-Gated \textsc{OrderObserver} and Computational Tests of Social Theory.} \textsc{OrderObserver} gates five stages of emergent order strictly on settled world events (completed trades, repaid obligations, facility repairs, and validated skill reuse), eliminating cheap-talk inflation. Using this observer alongside controlled interventions, we conduct computational tests of two foundational social-science mechanisms: Hayek's coupling between dispersed local knowledge and group selection, and the Olson--Ostrom threshold separating voluntary free-riding from local-monitoring commons stewardship.
\end{enumerate}

Across a 50-seed confounded benchmark, three reproduced external sandboxes, eight distinct 100-round LLM worlds, and a 16-community $2 \times 2$ factorial intervention, \textsc{OrdersLab} delivers four clear results: (1) additive ridge ALS flips confounded strategy rank recovery from $-0.585$ to $+0.798$ while UCB pruning retires $97.0\%$ of failing tactics; (2) on shared log-derived behavioral metrics, \textsc{OrdersLab} achieves the widest action repertoire (48--49 types) and strongest division of labor (pairwise JSD $0.332$--$0.367$); (3) ablations and our Ostrom intervention confirm that proactive self-evolution sustains Stage-5 order and partner-exit discipline, whereas local visibility crosses Olson's zero-repair threshold to elicit three voluntary commons repairs; and (4) the $2 \times 2$ intervention provides controlled mechanistic evidence for Hayek's knowledge-selection coupling, as dispersed local knowledge ($+0.045$ headroom) and structure-preserving packets ($0.379$ vs.\ $0.271$ adoption) drive held-out transfer and peak specifically when selection acts on dispersed discovery ($\beta_{K \times S} = +0.0614$).

\begin{figure*}[t]
    \centering
    \includegraphics[width=0.96\textwidth]{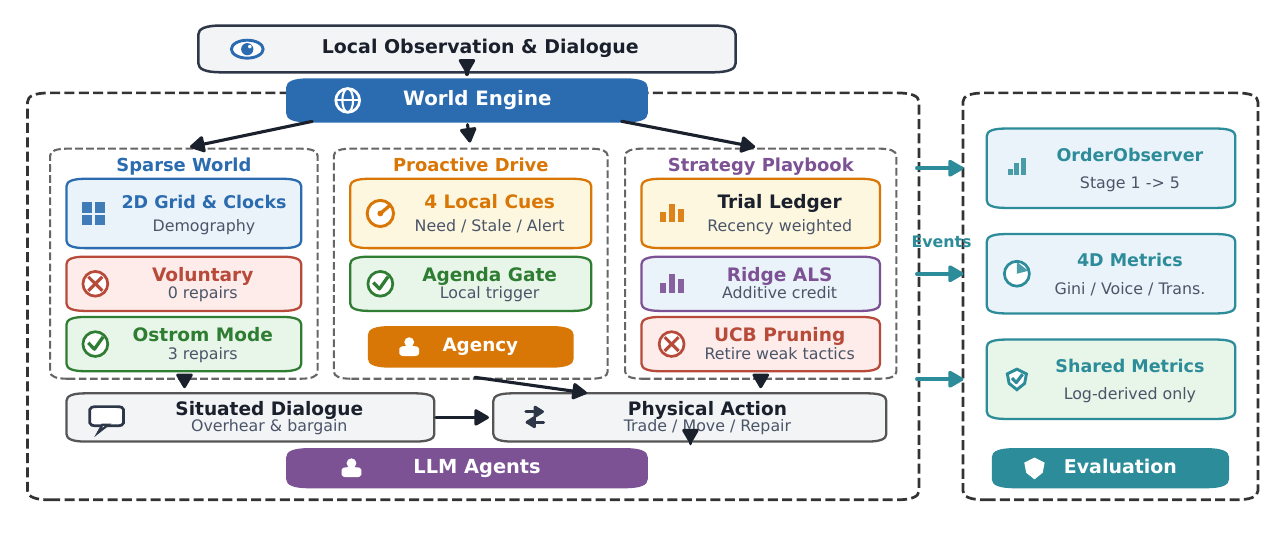}
    \caption{Architecture of \textsc{OrdersLab}. The world engine (left) integrates an institutionally sparse 2D world, \emph{Proactive Drive}, and \emph{Strategy Playbook} to produce situated dialogue and physical actions. The evaluation plane (right) consumes settled world events via the five-stage \textsc{OrderObserver}, four-dimensional sociological metrics, and shared log-derived metrics.}
    \label{fig:architecture}
\end{figure*}

\section{Related Work}
\label{sec:related}

\paragraph{LLM Multi-Agent Social Sandboxes.}
Existing LLM social simulations follow three main trajectories. Everyday-life sandboxes pioneered by Smallville \citep{park2023generative} pair spatial memory streams with periodic reflection to support open dialogue and information diffusion, yet omit material scarcity, bilateral economic settlement, and demographic turnover. Large-scale and narrative platforms such as \textsc{Concordia} \citep{vezhnevets2023concordia}, \textsc{OASIS} \citep{yang2024oasis}, \textsc{AgentSociety} \citep{piao2025agentsociety}, and Project~Sid \citep{ahn2024project} scale population size or storytelling flexibility, typically organizing interaction through built-in platform feeds, macroeconomic markets, or scenario scripts. Focused game-theoretic and normative testbeds including \textsc{GovSim} \citep{piatti2024cooperate}, \textsc{EconAgent} \citep{li2024econagent}, the cultural Donor Game \citep{vallinder2025cultural}, and norm-formation studies \citep{ren2024emergence,dai2024artificial,ashery2025emergent} isolate single mechanisms such as harvest restraint, labor choice, or convention shifts within compact discrete action spaces. \textsc{OrdersLab} occupies a distinct synthesis: inside one institutionally sparse world with no written rulebooks, fixed prices, or central enforcers, it jointly couples spatial friction, seasonal shocks, bilateral bargaining and deferred credit, decaying public facilities, and biological demography so that specialization, local monitoring, and cultural inheritance co-evolve across 100-round horizons.

\paragraph{Self-Evolving and Proactive LLM Agents.}
Prior self-improving agents center on single-agent verbal reflection or skill libraries: \textsc{Reflexion} \citep{shinn2023reflexion} revises task plans through textual feedback, \textsc{Voyager} \citep{wang2023voyager} accumulates executable code skills in Minecraft, and \textsc{ExpeL} \citep{zhao2024expel} distills cross-trial natural-language insights. In multi-agent societies, however, outcomes are heavily confounded by ecological fluctuations and shifting partners: verbal summaries and raw success averages routinely blame sound tactics for bad seasons or unreliable counterparts, while praising lucky habits. \textsc{OrdersLab} resolves both failure modes by pairing a continuous local-priority \emph{Proactive Drive} with a \emph{Strategy Playbook} that explicitly separates context, partner, and tactic effects via recency-weighted additive ridge ALS and permanently prunes weak tactics through residual UCB bounds.

\paragraph{Simulation Grounding and Social Theory.}
Recent methodological reviews warn that fluent dialogue and LLM-as-judge impressions frequently mask shallow coordination \citep{larooij2025validation}, calling for behaviorally grounded evaluation and controlled interventions. Institutional and evolutionary social science supplies concrete observable structures for such grounding: Hayek's dispersed-knowledge coordination and cultural-evolution debates \citep{hayek1945use,hayek1988fatal,vanberg1986spontaneous}, Olson's free-rider bottleneck \citep{olson1965logic}, Ostrom's local monitoring principles \citep{ostrom1990governing}, Hirschman's voice and partner exit \citep{hirschman1970exit}, Boyd and Richerson's vertical, oblique, and horizontal transmission channels \citep{boyd1985culture}, Price's multi-level selection decomposition \citep{price1970selection}, and Bowles and Fochesato's empirical Gini reference band for small-scale human societies \citep{bowles2024origins}. Unlike text-scored benchmarks, our \textsc{OrderObserver} binds every developmental stage directly to settled physical world events.

\section{\textsc{OrdersLab} Framework}
\label{sec:method}

\textsc{OrdersLab} couples three layers (Figure~\ref{fig:architecture}): (1) a proactive, self-evolving agent cognitive loop, (2) an institutionally sparse multi-generational sandbox, and (3) a physical-event-gated evaluation plane. Complete formal equations, notation, and algorithms appear in Appendices~\ref{app:formal}--\ref{app:operators}.

\subsection{Proactive and Self-Evolving Agent Cognition}
\label{sec:cognition}

\begin{figure*}[t]
    \centering
    \includegraphics[width=0.94\textwidth]{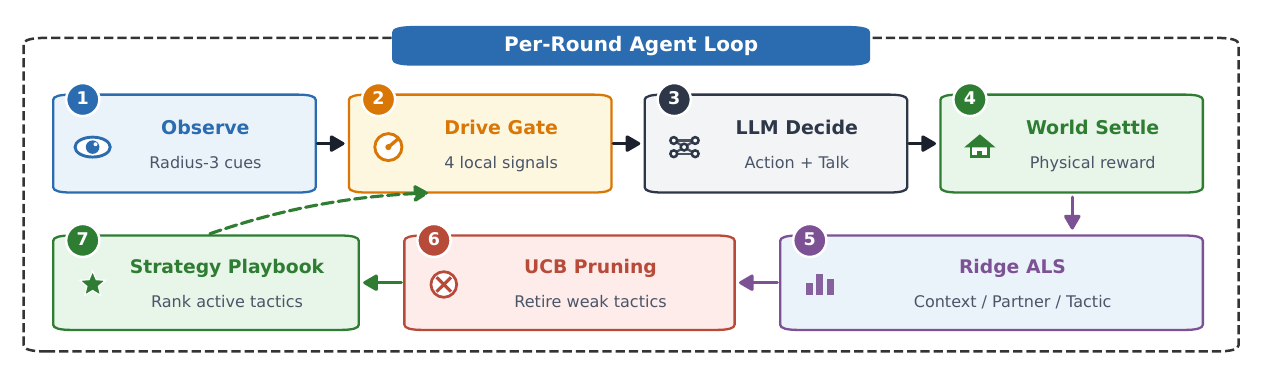}
    \caption{Seven-step per-round agent loop: radius-3 local observation, four-signal \emph{Proactive Drive}, LLM decision, physical world settlement, recency-weighted additive ridge ALS attribution, residual UCB pruning, and ranked \emph{Strategy Playbook} feedback.}
    \label{fig:cognition_flow}
\end{figure*}

Reactive LLM agents face two compounding failures over long horizons: without an endogenous agenda, behavior drifts into repetitive foraging; without structured credit assignment, shifting seasons and partners corrupt experience into noisy heuristics. Each simulation round in \textsc{OrdersLab} executes a seven-step cognitive loop (Figure~\ref{fig:cognition_flow}). Agents first observe tiles, inventory cues, nearby actors, and overheard dialogue strictly within Chebyshev radius $3$. \emph{Proactive Drive} then synthesizes the agent's most urgent local agenda, which combines with ranked tactics from the \emph{Strategy Playbook} to guide one grounded physical action plus optional situated dialogue. Once the world engine settles physical consequences, the playbook updates per-tactic utility via additive ridge ALS and retires consistently underperforming tactics through residual UCB pruning.

\paragraph{Proactive Drive.}
Without injecting normative rules or theoretical terminology, \emph{Proactive Drive} aggregates four strictly local signals into a bounded intensity $d_i(t) \in [0,1]$: (1) a \emph{survival deficit} signal tracking shortfalls in food, water, and vitality; (2) a \emph{routine staleness} signal growing across consecutive identical actions to break repetitive loops; (3) a \emph{goal gap} signal capturing unfinished personal or household targets such as provisioning, care, or skill practice; and (4) a \emph{disturbance alert} triggered by local shocks, decaying facilities, or partner defaults within radius $3$. Across realistic scarcity, the module operates as a continuous local-priority scheduler (empirical mean $0.472$--$0.507$, active every round), dynamically elevating whichever local tension matters most right now so agents initiate cross-tile foraging, counter-offers, enforcement, or repair while keeping the full action space open.

\paragraph{Strategy Playbook (Additive Ridge ALS \& UCB Pruning).}
Raw tactic averages break down in multi-agent societies because ecological shocks and partner heterogeneity systematically bias observed rewards: a strong exchange tactic tested during drought or with a defaulting partner can score below a poor rule executed in a bountiful season. Each agent therefore maintains a rolling 120-trial \emph{Strategy Playbook}. After every settled action, the ledger records composite outcome $y_j$, equally weighting ledger-standardized action success ($+1.0$ vs.\ $-0.75$) and an action-outcome score ($1.0$ settled cooperative actions, $0.65$ solo production, $0.5$ other valid actions, $0.0$ failed actions; exact equations in Appendix~\ref{app:formal}). Each record receives exponential recency and provenance weight $w_j = \gamma^{t-t_j}\alpha_{\text{src}}$ ($\gamma=0.85$, weighting direct experience at $1.0$ over socially shared advice at $0.35$ so unverified hearsay cannot override personal evidence). Using 25 alternating least squares (ALS) sweeps, the playbook fits an additive ridge decomposition:
\begin{equation}
\hat{y}_j = \mu + c_{\text{ctx}(j)} + p_{\text{partner}(j)} + \theta_{s(j)},
\label{eq:als_main}
\end{equation}
where $\mu$ captures the agent baseline, $c_{\text{ctx}}$ absorbs situational context (location, scarcity state, and active shock), $p_{\text{partner}}$ absorbs partner-specific reliability, and $\theta_s$ isolates the net marginal effect of tactic $s$. Once a tactic clears its grace period ($m_s \ge 5$ observations and effective sample size $n_{\text{eff}} > 1.5$), the playbook computes an exponentially weighted residual mean $\theta_s^{\text{inv}}$ ($\rho_{\text{inv}}=0.90$) and standard error $\text{SE}_s$ after subtracting context and partner baselines, retiring any tactic whose 95\% upper confidence bound falls below margin: $\theta_s^{\text{inv}} + 1.64\,\text{SE}_s < -0.05$. Retired tactics enter a tombstone set that prevents resurrecting discredited habits (Algorithm~\ref{alg:als_ucb}). Agents may also share validated tactics verbally with nearby peers; recipients log social advice at lower provenance weight ($0.35$) until personal execution confirms its physical payoff.

\subsection{Institutionally Sparse Multi-Generational Sandbox}
\label{sec:sandbox}

\begin{figure}[t]
    \centering
    \includegraphics[width=0.96\columnwidth]{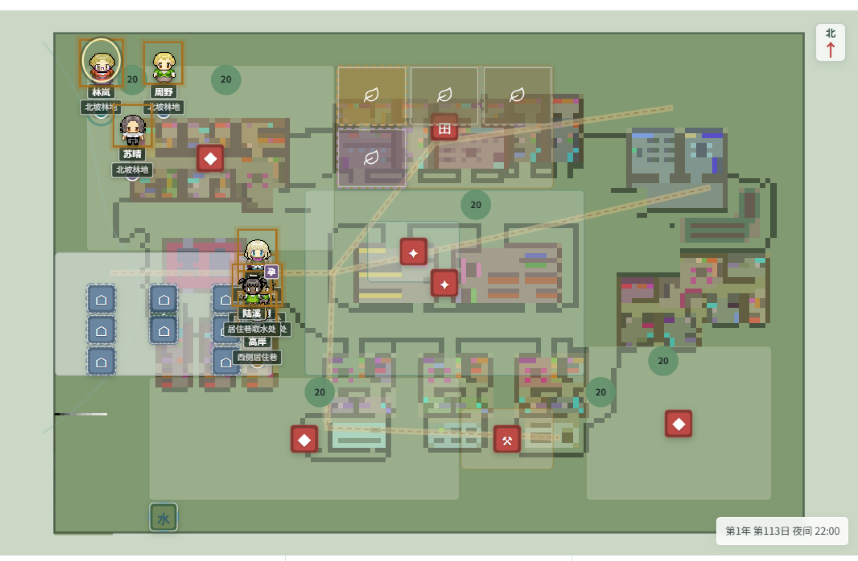}
    \caption{Simulated 2D settlement canvas in \textsc{OrdersLab}, illustrating heterogeneous resource tiles, shared facilities, and locally situated agents interacting within radius-3 visibility.}
    \label{fig:world_snapshot}
\end{figure}

\textsc{OrdersLab} situates 9--12 initial agents on a spatially heterogeneous 2D settlement map comprising forests, riverbanks, farmland, and three shared facilities: a well, granary, and workshop (Figure~\ref{fig:world_snapshot}). The environment is \emph{institutionally sparse}: it initializes zero written rulebooks, zero fixed prices, zero voting protocols, zero central enforcers, and zero global welfare scores, and agent prompts contain no sociological or economic theory terms (Appendix~\ref{app:repro}). Because resources are spatially separated and seasonal shocks disrupt local yields, no individual can remain self-sufficient indefinitely; agents rely on spatial foraging, farming, bilateral offers with explicit counter-offers, deferred-repayment credit obligations, mutual aid, and verbal skill transmission. When a partner defaults, agents hold no police power and must discipline exchange through decentralized market refusal, reputation sharing, or partner exit. An abstract biological clock ($14$ days/round, $\approx 26$ rounds/year) governs voluntary adult partnership, childbirth, youth maturation, and aging, with unmet survival needs inflicting $-1.5$ health per round so households must sustain provisioning and transmit productive skills across cohorts.

The three shared facilities decay continuously and degrade below integrity $0.35$, creating an endogenous collective-action dilemma without artificial fines: repairing a well or granary costs an individual's own round and materials, while the repaired facility benefits every nearby resident. To isolate non-coercive governance thresholds, \emph{Ostrom Mode} adds zero central enforcement, taxes, or automatic penalties, exposing only local facility integrity and recent maintenance history within existing radius-3 visibility.

\subsection{Physical-Event-Gated \textsc{OrderObserver} and Shared Metrics}
\label{sec:observer}

Fluent dialogue creates a subtle evaluation trap in LLM societies: agents can verbally promise cooperation and fairness while failing to deliver physically. To eliminate cheap-talk inflation, \textsc{OrderObserver} gates five developmental stages of social order strictly on settled world events:
\begin{itemize}
    \item \textbf{Stage~1 (Local Routines):} Repeated spatial foraging or production regularities by individual actors.
    \item \textbf{Stage~2 (Bilateral Reciprocity):} Settled bilateral trades, counter-offer closures, or fulfilled mutual-aid transfers.
    \item \textbf{Stage~3 (Maintained Norms):} Multi-round obligation repayments or active market refusals targeting past defaulters.
    \item \textbf{Stage~4 (Validated Social Learning):} Shared practices that subsequently succeed in the recipient's own physical actions.
    \item \textbf{Stage~5 (Durable Order):} Concurrent persistence of reciprocity norms and validated skill lineages across ecological shocks or generational cohorts.
\end{itemize}
Pure verbal agreements never advance a stage. For cross-platform evaluation, we pair \textsc{OrderObserver} with six strictly log-derived behavioral metrics applicable across multi-agent traces (\emph{Action Entropy}, bilingual \emph{Distinct-2}, \emph{Vitality Retention}, \emph{Pairwise JSD Division of Labor}, \emph{Wealth Gini} marked \texttt{N/A} when a sandbox lacks a material economy, and \emph{Relational Selectivity}) alongside an explicit qualitative environment capability profile (exact formulas in Appendix~\ref{app:operators}).

\section{Experiments}
\label{sec:experiments}

\subsection{Experimental Design and Confounded Recovery}
\label{sec:setup}

Our empirical evaluation answers four questions: (1) Can our \emph{Strategy Playbook} recover latent tactic quality and prune bad habits under severe partner and context confounding? (50-seed synthetic recovery benchmark); (2) What behavioral richness and structural capabilities does \textsc{OrdersLab} unlock relative to prior LLM sandboxes? (cross-sandbox comparison against reproduced Smallville \citep{park2023generative}, \textsc{GovSim} \citep{piatti2024cooperate}, and the cultural Donor Game \citep{vallinder2025cultural}); (3) How do \emph{Proactive Drive}, \emph{Strategy Playbook}, and local observability shape 100-round order and commons governance? (eight distinct 100-round worlds covering four progressive configurations, three ablations, and \emph{Ostrom Mode}, where Run~4 serves as \emph{Full Voluntary}, totaling 800 live rounds); and (4) How do dispersed knowledge and between-group selection govern transfer to unseen ecologies? (16-community $2 \times 2$ factorial). All live simulations share \texttt{deepseek-flash} ($T=0.4$, seed $4262$) and theory-free prompts (decoding settings, hyperparameters, and reproduction deltas in Appendix~\ref{app:repro}).

\paragraph{Confounded Tactic Recovery (50 Seeds).}
To validate statistical credit assignment independently of LLM priors and action-score weights, we fix the action-outcome score at $0.5$ and run our exact playbook implementation across 50 random seeds (100 trials/seed, 6 tactics with ground-truth effects from $+0.60$ to $-0.60$; Appendix~\ref{app:mock}). In $72\%$ of trials, strong tactics are deliberately paired with harsh contexts and unreliable partners while weak tactics meet favorable contexts and reliable partners, creating severe anti-correlated confounding. As shown in Figure~\ref{fig:hsf_synth}(b) and Table~\ref{tab:synth_recovery}, standard estimators fail completely: naive raw means and recency-weighted means invert the true ranking (Spearman $\rho = -0.585 \pm 0.132$ and $-0.359 \pm 0.392$; RMSE $0.811$ and $0.881$; Top-1 accuracy $0.0\%$ and $8.0\%$). By explicitly absorbing context and partner baselines, additive ridge ALS cuts RMSE by $59.5\%$ to $0.329 \pm 0.058$, flips rank correlation to $+0.798 \pm 0.159$, and lifts Top-1 identification to $68.0\%$. Paired with ALS residuals, UCB pruning eliminates $97.0\% \pm 12.0\%$ of weak tactics while retaining $88.7\%$ of strong ones ($11.3\% \pm 17.3\%$ false retirement), establishing that the playbook reliably separates genuine tactic value from partner and environmental noise.

\subsection{Cross-Sandbox Behavioral Comparison}
\label{sec:cross_sandbox}

\begin{figure*}[t]
    \centering
    \includegraphics[width=0.96\textwidth]{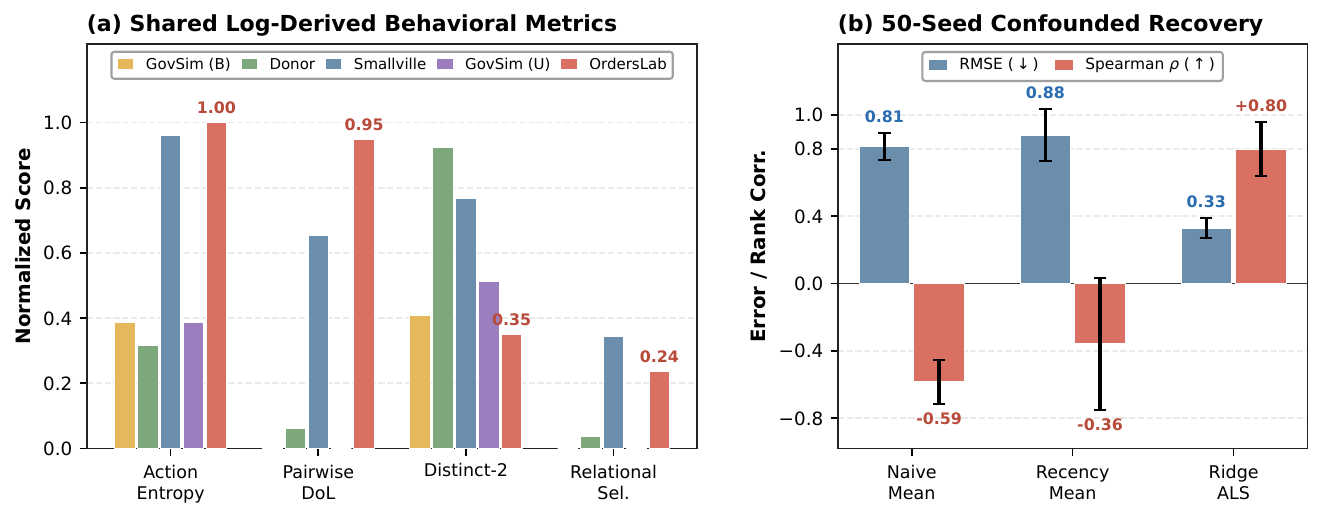}
    \caption{(a) Strictly log-derived behavioral metrics shared across all five sandboxes. (b) 50-seed synthetic confounded parameter recovery comparing Naive Mean, Recency Mean, and Additive Ridge ALS (mean $\pm$ std).}
    \label{fig:hsf_synth}
\end{figure*}

\begin{table*}[t]
\centering
\footnotesize
\setlength{\tabcolsep}{4.2pt}
\begin{tabular}{@{}lccccccc@{}}
\toprule
\textbf{Sandbox} & \textbf{Ent (Types)} & \textbf{D-2} & \textbf{Vit.} & \textbf{JSD (DoL)} & \textbf{Gini} & \textbf{Sel.} & \textbf{HSF-Beh} \\
\midrule
\textsc{GovSim} (Base.) & 0.387 (2) & 0.408 & \textbf{1.000} & 0.000 & 0.800 & 0.000 & 0.373 \\
\textsc{GovSim} (Univ.) & 0.387 (2) & 0.512 & 0.955 & 0.000 & 0.215 & 0.000 & 0.476 \\
Donor Game & 0.316 (4) & \textbf{0.924} & \textbf{1.000} & 0.021 & 0.076 & 0.037 & 0.474 \\
Smallville & 0.961 (9) & 0.767 & \textbf{1.000} & 0.229 & N/A & \textbf{0.344} & 0.745 \\
\midrule
\textsc{OrdersLab} (Vol.) & \textbf{1.000} (48) & 0.350 & \textbf{1.000} & 0.332 & 0.513 & 0.236 & \textbf{0.756} \\
\textsc{OrdersLab} (Ostrom) & \textbf{1.000} (49) & 0.334 & \textbf{1.000} & \textbf{0.367} & 0.594 & 0.197 & 0.739 \\
\bottomrule
\end{tabular}
\caption{Cross-sandbox comparison on strictly log-derived behavioral metrics. Smallville omits a material economy, so Wealth Gini is \texttt{N/A} and its applicable mean (\textbf{HSF-Beh}) averages the five applicable metrics ($0.745$).}
\label{tab:cross_sandbox}
\end{table*}

\begin{table}[t]
\centering
\footnotesize
\setlength{\tabcolsep}{3.0pt}
\begin{tabular}{@{}lcccccc@{}}
\toprule
\textbf{Sandbox} & \textbf{Sp.} & \textbf{Sh.} & \textbf{Cr.} & \textbf{Dm.} & \textbf{Cm.} & \textbf{EG} \\
\midrule
\textsc{GovSim} & -- & -- & -- & -- & \checkmark & -- \\
Donor Game & -- & -- & \checkmark & -- & -- & -- \\
Smallville & \checkmark & -- & -- & -- & -- & -- \\
\textsc{OrdersLab} & \checkmark & \checkmark & \checkmark & \checkmark & \checkmark & \checkmark \\
\bottomrule
\end{tabular}
\caption{Environment capability coverage across sandboxes: Spatial friction (\textbf{Sp.}), Shocks (\textbf{Sh.}), Credit/exchange (\textbf{Cr.}), Demography (\textbf{Dm.}), Commons dilemma (\textbf{Cm.}), and Event-gated order (\textbf{EG}).}
\label{tab:capabilities}
\end{table}

Table~\ref{tab:cross_sandbox} and Figure~\ref{fig:hsf_synth}(a) compare all five sandboxes under the shared backbone on strictly log-derived behavioral metrics and environment capabilities. \textsc{OrdersLab} leads decisively on the two behavioral hallmarks of complex social organization. First, its action repertoire spans 48--49 distinct physical and social action types (action entropy $1.000$), encompassing spatial movement, heterogeneous production, bargaining and counter-offers, credit settlement, care, and skill sharing, compared with 9 types in Smallville, 4 in Donor Game, and 2 in \textsc{GovSim}. Second, pairwise-JSD division of labor reaches $0.332$ (Voluntary) and $0.367$ (Ostrom), far exceeding Smallville ($0.229$), Donor Game ($0.021$), and homogeneous \textsc{GovSim} ($0.000$). This specialization arises without pre-assigned job roles as spatial resource separation and survival pressure push agents into complementary production and exchange niches.

Across 100 rounds and 371--400 multi-round utterances, \textsc{OrdersLab} sustains $1.000$ vitality retention and achieves the highest applicable behavioral mean ($0.756$). Its Voluntary wealth distribution ($\text{Gini}=0.513$) falls squarely within the Bowles--Fochesato empirical band $[0.15, 0.55]$ for small-scale human societies \citep{bowles2024origins}, while active targeted reciprocity in \emph{Ostrom Mode} expands surplus differentiation ($\text{Gini}=0.594$). Higher Distinct-2 and relational selectivity in Donor Game ($0.924$ over 12 utterances) and Smallville ($0.767$ over 72 utterances, with no material economy) naturally reflect short-horizon conversational density rather than sustained economic coordination. The capability matrix in Table~\ref{tab:capabilities} highlights the core design advance: \textsc{OrdersLab} is the only platform unifying spatial friction, shocks, bilateral credit, demography, commons dilemmas, and physical-event-gated order in one testbed.

\subsection{Long-Horizon Progressive Dynamics}
\label{sec:longitudinal}

\begin{table*}[t]
\centering
\footnotesize
\setlength{\tabcolsep}{4.8pt}
\begin{tabular}{@{}lccccccc@{}}
\toprule
\textbf{Config (100r)} & \textbf{Stage} & \textbf{Trades} & \textbf{Ctr.} & \textbf{Repay} & \textbf{Switch} & \textbf{Enf/Viol} & \textbf{Gini} \\
\midrule
Run 1 (Sparse) & 5 & 4 & -- & 0.00 & 0.50 & 2/2 & 0.514 \\
Run 2 (+Civic) & 5 & 7 & -- & 1.00 & 1.00 & 0/1 & 0.463 \\
Run 3 (+Bargain) & 5 & 9 & 11 & 0.00 & 0.79 & 1/1 & 0.604 \\
Run 4 (Full Vol.$^*$) & 5 & 12 & 13 & 1.00 & 0.81 & 1/1 & 0.513 \\
\bottomrule
\end{tabular}
\caption{Four progressive 100-round configurations unlocking optional civic deliberation and bilateral counter-offers. $^*$Run~4 is \emph{Full Voluntary} in Table~\ref{tab:ablation}.}
\label{tab:longitudinal}
\end{table*}

Table~\ref{tab:longitudinal} traces four progressive 100-round configurations as optional civic deliberation and bilateral counter-offers are activated. Without any written rulebook or fixed price list, all four configurations clear the physical-event gate to Stage-5 durable order. Unlocking bilateral counter-offers and deferred credit substantially deepens decentralized price discovery: settled trades triple from 4 in the minimal sparse baseline (Run~1) to 12 in the full voluntary world (Run~4) alongside 11--13 explicit counter-offers, while partner switching rises from $0.50$ to $0.79$--$1.00$ as agents actively screen counterparts based on reciprocity. Over $\approx 4$ simulated years in every run, households raise three new cohort members with zero deprivation deaths and transmit survival skills that younger agents validate through subsequent physical execution, demonstrating durable material and cultural continuity over long horizons.

\subsection{Controlled Interventions and Ablations}
\label{sec:interventions}

\begin{figure*}[t]
    \centering
    \includegraphics[width=0.96\textwidth]{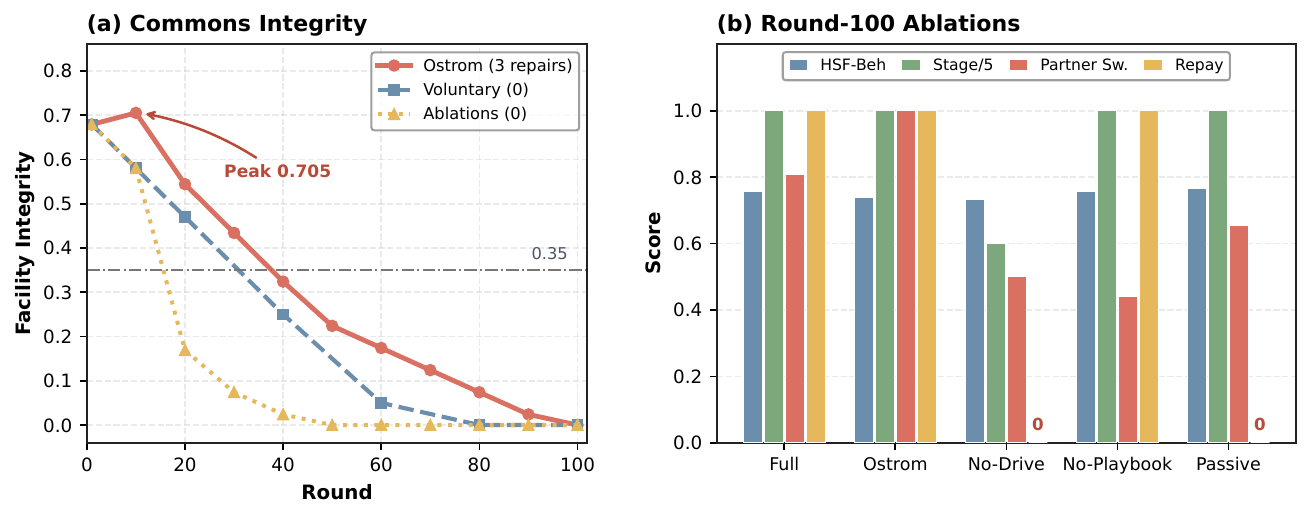}
    \caption{(a) Mean shared-facility integrity over 100 rounds: voluntary and ablated runs log zero repairs, whereas local visibility in \emph{Ostrom Mode} triggers three repairs (peak $0.705$). (b) Round-100 ablation comparison across direct log observables (\texttt{HSF-Beh}, Order Stage/5, Partner Switching, and Repayment).}
    \label{fig:ablation_ostrom}
\end{figure*}

\begin{table*}[t]
\centering
\footnotesize
\setlength{\tabcolsep}{4.6pt}
\begin{tabular}{@{}lccccccccc@{}}
\toprule
\textbf{Variant (100r)} & \textbf{Stage} & \textbf{Trades} & \textbf{Ctr.} & \textbf{Repay} & \textbf{Switch} & \textbf{Enf/Viol} & \textbf{Act./Ret.} & \textbf{Repairs} & \textbf{HSF-Beh} \\
\midrule
Full Voluntary & 5 & 12 & 13 & 1.00 & 0.808 & 1/1 & 143 / 9 & 0 & 0.756 \\
Ostrom Mode & 5 & 9 & 13 & 1.00 & \textbf{1.000} & 1/1 & 144 / 2 & \textbf{3} & 0.739 \\
\midrule
No-Proactive & \textbf{3} & 16 & 7 & 0.00 & 0.500 & 8/9 & 144 / 9 & 0 & 0.731 \\
No-Playbook & 5 & 11 & 6 & 1.00 & 0.440 & 0/2 & 8 / 0 & 0 & 0.756 \\
Passive Memory & 5 & 14 & 8 & 0.00 & 0.655 & 1/2 & 8 / 0 & 0 & 0.764 \\
\bottomrule
\end{tabular}
\caption{100-round ablation and Ostrom-regime intervention results across direct log observables: Order Stage, trades, counter-offers, repayment, partner switching, enforcement/violations, active/retired tactics, shared-facility repairs, and \texttt{HSF-Beh}.}
\label{tab:ablation}
\end{table*}

\paragraph{Cognitive Ablations.}
Table~\ref{tab:ablation} and Figure~\ref{fig:ablation_ostrom}(b) isolate the distinct contribution of each cognitive component. First, a sharp methodological insight emerges: surface behavioral breadth (\texttt{HSF-Beh}) stays tightly clustered across all five variants ($0.731$--$0.764$), showing that aggregate activity logs still look lively even when institutional coordination breaks down. Physical-event gating via \textsc{OrderObserver} is therefore essential to expose deep coordination failures. Mechanistically, the two modules play complementary roles:
\begin{itemize}
    \item \textbf{Removing \emph{Proactive Drive} (\emph{No-Proactive})} drops emergent order from Stage~5 to Stage~3, halves counter-offers (7 vs.\ 13), collapses obligation repayment to $0.00$, and spikes recorded violations to 9 (triggering 7 voice signals and 8 enforcement responses). Without a continuous local-priority agenda, passive agents still execute frequent shallow exchanges (16 trades) yet fail to sustain long-term credit discipline and cross-cohort validation.
    \item \textbf{Removing \emph{Strategy Playbook} (\emph{No-Playbook})} locks agents onto 8 static seed tactics with zero UCB pruning (vs.\ 143--144 active and 2--9 retired tactics in full runs), nearly halves partner switching ($0.440$ vs.\ $0.808$), cuts counter-offers to 6, and leaves both recorded violations unsanctioned ($0/2$). Without additive ridge attribution, agents fail to distinguish unreliable partners from bad contexts and lose adaptive partner exit.
    \item \textbf{Disabling Both (\emph{Passive Memory})} again collapses repayment to $0.00$ with zero tactic turnover, confirming that passive text memories cannot substitute for structured proactive self-evolution.
\end{itemize}

\paragraph{Commons Dilemma and Local Reciprocity Monitoring.}
Figure~\ref{fig:ablation_ostrom}(a) uncovers a sharp institutional threshold in public-goods governance. Across \emph{Full Voluntary} and all three cognitive ablations, agents log zero shared-facility repairs over 100 rounds despite brisk private exchange, allowing the well, granary, and workshop to decay monotonically past the $0.35$ degradation threshold. This outcome directly instantiates Olson's collective-action bottleneck \citep{olson1965logic}: even proactive, self-evolving agents prioritize excludable bilateral gains when maintenance contributions remain invisible. Introducing zero central authority, taxes, or automatic penalties, \emph{Ostrom Mode} exposes only local facility integrity and maintenance history within radius-3 visibility and immediately crosses the threshold: agents execute three voluntary repairs across facilities, raise mean integrity to a peak of $0.705$ at Round~11, delay degradation by $\approx 30$ rounds, and sustain the highest partner switching ($1.000$). Local observability alone therefore unlocks non-coercive stewardship where pure voluntarism stalls.

\paragraph{2$\times$2 Knowledge-Topology $\times$ Selection Intervention.}

\begin{figure*}[t]
    \centering
    \includegraphics[width=0.96\textwidth]{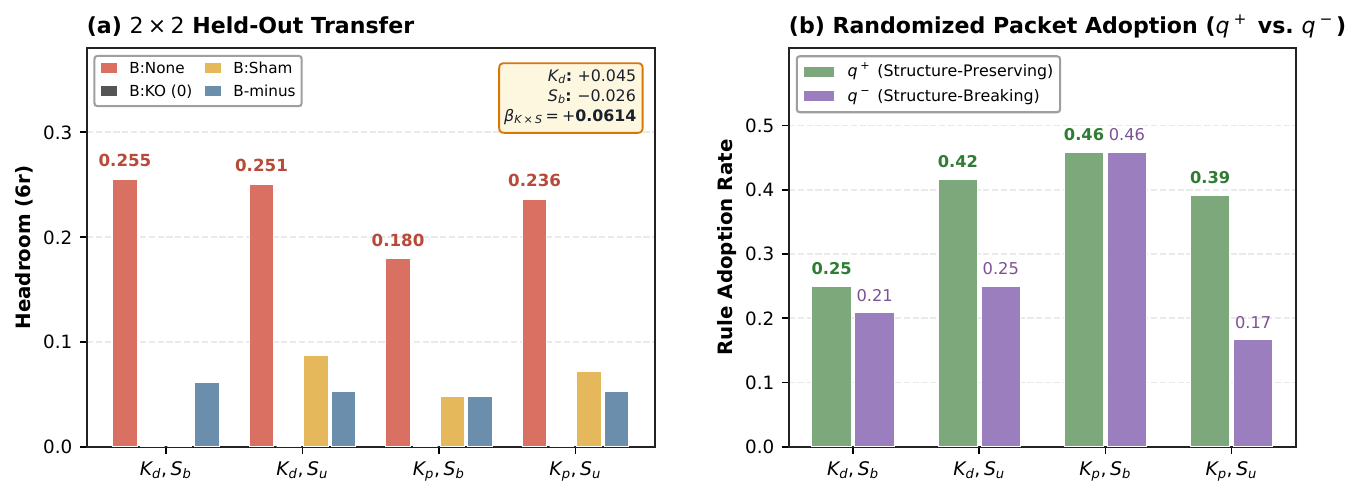}
    \caption{(a) Six-round normalized headroom in held-out World~$B$ and controls (\texttt{B:KO}, \texttt{B:Sham}, \texttt{B-minus}) across the $2 \times 2$ factorial ($K_d$ main effect $+0.045$, $S_b$ main effect $-0.026$, synergy $\beta_{K \times S} = +0.0614$). (b) Randomized packet adoption comparing structure-preserving ($q^+$) vs.\ structure-breaking ($q^-$) packets across all four cells.}
    \label{fig:kxs_transfer}
\end{figure*}

\begin{table*}[t]
\centering
\footnotesize
\setlength{\tabcolsep}{4.2pt}
\begin{tabular}{@{}lccccccc@{}}
\toprule
\textbf{Cell} & \textbf{B:None (AUC)} & \textbf{B:KO} & \textbf{B:Sham} & \textbf{B-minus} & \textbf{$q^+ / q^-$} & \textbf{Ord.\ G3} & \textbf{Price} \\
\midrule
$(K_d, S_b)$ & \textbf{0.255} (0.347) & 0.000 & 0.000 & 0.061 & 0.25 / 0.21 & 1.75 & $-0.042$ \\
$(K_d, S_u)$ & 0.251 (0.346) & 0.000 & 0.087 & 0.053 & 0.42 / 0.25 & 1.25 & $+0.028$ \\
$(K_p, S_b)$ & 0.180 (0.320) & 0.000 & 0.048 & 0.048 & 0.46 / 0.46 & 1.75 & $+0.020$ \\
$(K_p, S_u)$ & 0.236 (0.340) & 0.000 & 0.072 & 0.053 & 0.39 / 0.17 & \textbf{2.00} & $+0.015$ \\
\bottomrule
\end{tabular}
\caption{$2 \times 2$ factorial intervention (4 communities $\times$ 3 generations per cell): held-out World~$B$ headroom (coverage AUC in parentheses), $q$-knockout (\texttt{B:KO}), matched-sham (\texttt{B:Sham}), structure-removed World~\texttt{B-minus}, randomized packet adoption ($q^+/q^-$), Generation-3 Order Stage, and between-group Price covariance.}
\label{tab:kxs}
\end{table*}

To examine how knowledge topology and selection shape cross-ecology adaptability, we cross dispersed local knowledge ($K_d$) vs.\ a centralized planner summary ($K_p$) with between-group selection ($S_b$) vs.\ uniform retention ($S_u$) across 16 communities (4 communities $\times$ 3 generations per cell, transferred to unseen World~$B$; exact operators in Appendix~\ref{app:operators}). Table~\ref{tab:kxs} and Figure~\ref{fig:kxs_transfer} reveal two structured findings.

First, \textbf{dispersed local knowledge and structure-preserving transmission consistently drive held-out transfer}. Across World~$B$, $K_d$ averages $0.253$ normalized headroom vs.\ $0.208$ for centralized planning $K_p$ ($+0.045$). Three mechanism controls pin down what carries this gain: knocking out transmitted rules (\texttt{B:KO}) collapses headroom to $0.000$ in every cell; removing shared ecological structure (\texttt{B-minus}) drops headroom to $0.048$--$0.061$; and randomized packet trials favor structure-preserving $q^+$ over structure-breaking $q^-$ packets in three of four cells (mean adoption $0.379$ vs.\ $0.271$, Figure~\ref{fig:kxs_transfer}(b)), proving that transfer rests on locally evolved regularities matched to ecological complementarity. Second, \textbf{the transfer payoff of between-group selection depends critically on knowledge topology} ($\beta_{K \times S} = +0.0614$; coverage AUC interaction $+0.0221$). Paired with dispersed discovery, $(K_d, S_b)$ attains the highest held-out headroom ($0.255$) while its matched-sham control (\texttt{B:Sham}) drops cleanly to $0.000$ (vs.\ $0.048$--$0.087$ in the other cells), confirming zero template leakage. Applied to centralized planner summaries, however, selection amplifies brittle uniform directives and drops $(K_p, S_b)$ to the lowest transfer ($0.180$ vs.\ $0.236$ for $(K_p, S_u)$), accounting for the negative marginal $S_b$ difference ($0.218$ vs.\ $0.244$, $-0.026$), while $(K_p, S_u)$ peaks only on in-ecology Generation-3 order ($2.00$ vs.\ $1.75$; between-group Price covariance ranges from $-0.042$ to $+0.028$). This asymmetry captures the exact coupling condition behind Hayekian evolution: selection yields transferable adaptive order specifically when fed by dispersed local trial-and-error, whereas applying selection pressure to centralized directives prematurely locks in rigid plans.

\subsection{Implications for Social Theory}
\label{sec:theory_implications}

Taken together, the controlled interventions in Sections~\ref{sec:cross_sandbox}--\ref{sec:interventions} synthesize into three mechanistic insights for computational social science.

\paragraph{Hayek's Knowledge--Selection Coupling.}
Debates over Hayek's theory of cultural evolution often treat dispersed local knowledge and between-group selection as separate claims \citep{hayek1945use,hayek1988fatal,vanberg1986spontaneous}. Our $2 \times 2$ factorial sharpens this link at the mechanistic level: dispersed local discovery consistently raises transfer to unseen ecologies ($+0.045$ headroom over centralized planning, carried by structure-preserving $q^+$ rules), while between-group selection unlocks peak adaptability specifically when acting on that dispersed variation ($(K_d, S_b)$ reaches $0.255$ headroom with $0.000$ sham leakage and synergy $\beta_{K \times S} = +0.0614$). Imposing identical selection pressure on centralized directives ($(K_p, S_b)$) instead amplifies uniform rigidity and drops transfer to $0.180$. In this controlled testbed, evolutionary selection works as a complement to dispersed local experimentation rather than a substitute for it.

\paragraph{The Olson--Ostrom Public-Goods Threshold.}
Our 100-round trajectories draw a clean mechanistic boundary between private exchange and public stewardship. Under pure voluntarism, proactive self-evolving agents reliably build Stage-5 bilateral trade and credit order (Table~\ref{tab:longitudinal}) yet perform zero shared-facility repairs, reproducing Olson's free-rider bottleneck \citep{olson1965logic}. \emph{Ostrom Mode} shows that crossing this threshold requires no central authority or mandatory taxation: exposing local facility state and maintenance history within radius-3 visibility elicits three voluntary repairs, lifts peak integrity to $0.705$, and delays collapse by $\approx 30$ rounds, giving computational grounding to Ostrom's local-monitoring principle \citep{ostrom1990governing}.

\paragraph{Exit-Driven Discipline and Grounded Social Structure.}
Finally, our ablations and cross-sandbox logs link micro-level cognition to macro-level regularity. Durable order depends not on polite dialogue but on decentralized partner exit backed by deconfounded credit assignment (partner switching stays at $0.808$--$1.000$ in full runs vs.\ $0.440$ without the playbook), directly echoing Hirschman's exit discipline \citep{hirschman1970exit}. Concurrently, spatial scarcity and bilateral exchange induce spontaneous division of labor (pairwise JSD $0.332$--$0.367$) without pre-assigned roles and wealth dispersion matching empirical small-scale human ranges (Voluntary Gini $0.513$, \citealp{bowles2024origins}). Physical-event gating thus turns LLM simulations into accountable laboratories connecting individual adaptation to institutional theory \citep{larooij2025validation}.

\section{Conclusion}
\label{sec:conclusion}

We introduced \textsc{OrdersLab}, a multi-generational social evolution framework uniting a continuous local-priority \emph{Proactive Drive}, a \emph{Strategy Playbook} driven by recency-weighted additive ridge ALS and residual UCB pruning, and a physical-event-gated \textsc{OrderObserver} inside an institutionally sparse world. Across a 50-seed confounded benchmark, three reproduced sandboxes, eight distinct 100-round worlds, and a 16-community $2 \times 2$ factorial intervention, we established that additive ridge ALS recovers latent tactic quality under severe confounding ($\rho = +0.798$) while retiring $97.0\%$ of weak tactics, and that \textsc{OrdersLab} leads prior sandboxes in action breadth (48--49 types) and division of labor (pairwise JSD $0.332$--$0.367$). For social science, our controlled interventions provide physical-event-gated computational tests of two foundational institutional mechanisms: local observability crosses Olson's free-riding threshold to unlock Ostrom-style voluntary commons repair without central coercion, and Hayek's dispersed local knowledge drives cross-ecology transfer specifically when coupled with between-group selection ($\beta_{K \times S} = +0.0614$). All code, configurations, and logs will be released upon publication as a reproducible testbed for computational social science.

\section*{Limitations}

Five scope boundaries define clear next steps for this line of research. First, all live 100-round worlds and $2 \times 2$ factorial cells use a single LLM backbone (\texttt{deepseek-flash}) and a single seed ($4262$), establishing controlled generative plausibility and directional mechanism effects; multi-seed, multi-backbone replication across model families is a priority extension. Second, community size (9--12 agents; 4 communities over 3 generations in the factorial) yields small absolute counts for rare events such as defaults and explicit voice signals (1--9 per 100-round run) and operates under low adult baseline natural mortality ($0.0005$--$0.012/\text{yr}$); scaling population size and horizon length will increase statistical power for between-group selection and demographic turnover. Third, while prompts omit theoretical terms, the playbook's action-outcome term assigns a mild cooperative prior ($1.0$ vs.\ $0.65$ for solo production), and pretrained LLMs carry embedded social scripts; our 50-seed synthetic benchmark holds this term constant to isolate ALS attribution, and future neutral-weight ablations can further partition prior effects. Fourth, UCB tombstones are currently permanent; adding periodic re-exploration decay would allow tactic revival after full ecological reversals. Fifth, local visibility in \emph{Ostrom Mode} elicits initial repairs and delays decay by $\approx 30$ rounds but does not prevent eventual Round-100 degradation, motivating endogenous burden-sharing rules for permanent commons maintenance.

\section*{Ethics Statement}

\textsc{OrdersLab} is an academic multi-agent simulation using fictional personas and no human-subject or personal data. Demographic processes (partnership, birth, aging, and mortality) are represented solely as abstract, non-graphic state transitions; household formation applies strictly to voluntary adult agents, while dependent roles participate only in age-appropriate care and skill learning. All experiments were executed via standard APIs without bypassing safety safeguards, and no credentials are stored in code or released artifacts.

\bibliography{references}

\appendix
\section{Formal Cognition Model and Algorithms}
\label{app:formal}

Each round $t$, agent $i$ computes four local signals within Chebyshev radius $3$: unmet survival need $u^{\text{need}}_i(t)$, routine staleness $u^{\text{stale}}_i(t)$, unfinished private/household goal deficit $u^{\text{goal}}_i(t)$, and disturbance alert $u^{\text{alert}}_i(t)$, combined via convex weights $\sum_k \omega_k = 1$:
\begin{equation}
d_i(t) = \operatorname{clip}_{[0,1]}\!\left(\sum_{k \in \{\text{need,stale,goal,alert}\}} \omega_k \, u_i^{(k)}(t)\right).
\label{eq:drive_app}
\end{equation}
After world settlement, over a rolling ledger of up to $120$ trials, each trial records composite outcome $y_j = 0.5\,z(r_j) + 0.5\,b_j$, where $r_j \in \{+1.0, -0.75\}$ is action success/failure standardized by ledger mean and $\sqrt{\sigma_r^2 + 10^{-4}}$, and $b_j \in \{1.0, 0.65, 0.5, 0.0\}$ is the action-outcome score ($1.0$ settled cooperative/exchange actions, $0.65$ solo production, $0.5$ other valid actions, $0.0$ failed actions). Each historical trial $j$ observed at round $t_j \le t$ receives recency and provenance weight
\begin{equation}
w_j = \gamma^{t - t_j}\,\alpha_{\text{src}(j)},
\label{eq:weight_app}
\end{equation}
with recency decay $\gamma = 0.85$ and provenance weight $\alpha_{\text{direct}} = 1.0 > \alpha_{\text{social}} = 0.35$. Because nominal candidate propensity is uniform ($\pi_j = 1/K_j$, so $K_j\pi_j \equiv 1$), the playbook solves the recency- and source-weighted additive ridge objective directly without IPW reweighting ($T_{\text{ALS}} = 25$ iterations; $\lambda_c = \lambda_p = 10^{-3}$; $\lambda_\theta = 10^{-3} + 0.25\,\alpha_{\text{prior}}$):
\begin{align}
\min_{\mu,\mathbf{c},\mathbf{p},\boldsymbol{\theta}}
&\sum_{j} w_j \bigl(y_j - \mu - c_{\text{ctx}(j)} - p_{\text{partner}(j)} - \theta_{s(j)}\bigr)^2 \nonumber \\
&+ \lambda_c \|\mathbf{c}\|_2^2 + \lambda_p \|\mathbf{p}\|_2^2 + \lambda_\theta \|\boldsymbol{\theta}\|_2^2.
\label{eq:als_obj}
\end{align}
After ALS convergence, for each tactic $s$ we compute residualized outcomes $e_j = y_j - \hat{\mu} - \hat{c}_{\text{ctx}(j)} - \hat{p}_{\text{partner}(j)}$ over its trial set $\mathcal{J}_s$, exponential residual weights $\tilde{w}_j = \rho_{\text{inv}}^{\text{rank}(j)}$, effective sample size $n_{\text{eff}}(s) = (\sum \tilde{w}_j)^2 / \sum \tilde{w}_j^2$, weighted mean $\theta_s^{\text{inv}}$, and standard error $\text{SE}_s = \sqrt{\hat{\sigma}_s^2 / n_{\text{eff}}(s)}$. Tactic $s$ is retired to the tombstone set whenever $m_s \ge 5$, $n_{\text{eff}}(s) > 1.5$, and $\theta_s^{\text{inv}} + 1.64\,\text{SE}_s < -0.05$ (Algorithm~\ref{alg:als_ucb}; notation in Table~\ref{tab:notation}).

\begin{algorithm}[t]
\caption{Additive Ridge ALS and Residual UCB Pruning}
\label{alg:als_ucb}
\small
\begin{algorithmic}[1]
\Require Trial ledger $\mathcal{D} = \{(t_j, \text{ctx}_j, \text{partner}_j, s_j, y_j, \text{src}_j)\}$; decay $\gamma$; penalties $(\lambda_c, \lambda_p, \lambda_\theta)$; grace $n_{\text{grace}}=5$; $z_{\text{ret}}=1.64$; $\tau_{\text{ret}}=0.05$.
\State Compute trial weights $w_j \leftarrow \gamma^{t - t_j}\,\alpha_{\text{src}_j}$ for all $j \in \mathcal{D}$.
\State Initialize $\mu \leftarrow \frac{\sum w_j y_j}{\sum w_j}$, $\mathbf{c} \leftarrow \mathbf{0}$, $\mathbf{p} \leftarrow \mathbf{0}$, $\boldsymbol{\theta} \leftarrow \mathbf{0}$.
\For{$\text{iter} = 1 \dots T_{\text{ALS}}$}
    \State Update each $c_k \leftarrow \frac{\sum_{j:\text{ctx}_j=k} w_j(y_j - \mu - p_{\text{partner}_j} - \theta_{s_j})}{\lambda_c + \sum_{j:\text{ctx}_j=k} w_j}$.
    \State Update each $p_u \leftarrow \frac{\sum_{j:\text{partner}_j=u} w_j(y_j - \mu - c_{\text{ctx}_j} - \theta_{s_j})}{\lambda_p + \sum_{j:\text{partner}_j=u} w_j}$.
    \State Update each $\theta_s \leftarrow \frac{\sum_{j:s_j=s} w_j(y_j - \mu - c_{\text{ctx}_j} - p_{\text{partner}_j})}{\lambda_\theta + \sum_{j:s_j=s} w_j}$.
    \State Re-center $\mu$ and zero-mean $(\mathbf{c}, \mathbf{p}, \boldsymbol{\theta})$.
\EndFor
\For{each active tactic $s$ with count $m_s = |\mathcal{J}_s|$}
    \State Residualize $e_j \leftarrow y_j - \mu - c_{\text{ctx}_j} - p_{\text{partner}_j}$ for $j \in \mathcal{J}_s$.
    \State Compute exponentially weighted mean $\theta_s^{\text{inv}}$, $n_{\text{eff}}(s)$, and $\text{SE}_s$.
    \If{$m_s \ge n_{\text{grace}}$ \textbf{and} $n_{\text{eff}}(s) > 1.5$ \textbf{and} $\theta_s^{\text{inv}} + z_{\text{ret}}\,\text{SE}_s < -\tau_{\text{ret}}$}
        \State Retire $s$ into tombstone set $\mathcal{T}_i$.
    \EndIf
\EndFor
\end{algorithmic}
\end{algorithm}

\begin{table}[t]
\centering
\footnotesize
\setlength{\tabcolsep}{3.0pt}
\begin{tabular}{@{}p{1.8cm} p{5.1cm}@{}}
\toprule
\textbf{Symbol} & \textbf{Definition} \\
\midrule
$d_i(t)$ & Local proactive drive intensity in $[0,1]$ \\
$w_j$ & Recency- and source-weighted trial weight \\
$\mu, c, p, \theta$ & Baseline, context, partner, and tactic effects \\
$\theta_s^{\text{inv}}, \text{SE}_s$ & Residualized tactic mean and standard error \\
$n_{\text{eff}}(s)$ & Exponential effective sample size for tactic $s$ \\
$K_d / K_p$ & Dispersed local vs.\ centralized planner topology \\
$S_b / S_u$ & Between-group selection vs.\ uniform retention \\
$\beta_{K\times S}$ & $2 \times 2$ interaction contrast on held-out headroom \\
\bottomrule
\end{tabular}
\caption{Summary of key mathematical notation.}
\label{tab:notation}
\end{table}

\section{Operator and Metric Definitions}
\label{app:operators}

\paragraph{$2 \times 2$ Factorial Operators and Transfer Controls.}
\textbf{$K_d$ vs.\ $K_p$:} Under $K_d$, agents observe only radius-3 local state; under $K_p$, a centralized planner broadcasts a global summary directive each round.
\textbf{$S_b$ vs.\ $S_u$:} At generation end, $S_b$ replicates the cultural packets of the top two communities (by survival and goal coverage) into the bottom two, whereas $S_u$ retains each community's own packets.
\textbf{World~$B$, $B^-$, \texttt{B:KO}, \texttt{B:Sham}:} Evolved Generation-3 packets are evaluated over 6 rounds in unseen ecological World~$B$ (sharing latent complementarity structure) and in $B^-$ (structure removed). \texttt{B:KO} strips all transmitted rules; \texttt{B:Sham} substitutes length- and trigger-matched sham templates.
\textbf{Coverage AUC \& Normalized Headroom:} Coverage AUC is the 6-round mean fraction of active private survival goals satisfied; normalized headroom is $(C_{\text{eval}} - C_{\text{floor}}) / (1 - C_{\text{floor}})$ above the empty-packet baseline $C_{\text{floor}}$.
\textbf{$q^+ / q^-$ Packet Trials:} Communities receive randomized injections of either structure-preserving ($q^+$) or structure-breaking ($q^-$) packets; adoption measures the fraction of subsequent eligible actions following the packet.
\textbf{Interaction Contrast:} $\beta_{K \times S} = (\bar{H}_{K_d, S_b} - \bar{H}_{K_d, S_u}) - (\bar{H}_{K_p, S_b} - \bar{H}_{K_p, S_u})$.

\paragraph{Sociological and Log-Derived Behavioral Metrics.}
\textbf{Between-Group Price Covariance:} $\operatorname{Cov}_g(w_g, \bar{z}_g)$ between relative community fitness $w_g$ and mean trait $\bar{z}_g$ \citep{price1970selection}.
\textbf{Voice/Exit and Sanction Metrics:} \emph{Partner Switching} is the share of negative interactions followed by switching partners; \emph{Voice-to-Adjustment} is the fraction of explicit voice events followed by behavioral adjustment (marked \texttt{N/A} when zero voice events occur); \emph{Exemption Rate} is the share of recorded violations receiving neither sanction nor market refusal.
\textbf{Six Shared Log-Derived Behavioral Metrics:}
(1) \emph{Action Entropy Ratio}: $\min(1, H(\text{actions}) / \ln 6)$;
(2) \emph{Distinct-2}: unique bilingual CJK/word bigrams divided by total bigrams, smoothed by $\min(1, |\text{bigrams}|/40)$;
(3) \emph{Vitality Retention}: ratio of per-actor activity rate in the final $30\%$ vs.\ initial $30\%$ of steps, clipped to $[0,1]$;
(4) \emph{Pairwise JSD (DoL)}: mean base-2 Jensen--Shannon divergence across all pairs of actors' action distributions (normalized score $\min(1, \text{JSD}/0.35)$);
(5) \emph{Wealth Gini}: Gini coefficient over active actors' final wealth/inventory, scored $1.0$ inside $[0.15, 0.55]$ and linearly tapered outside, or marked \texttt{N/A} and excluded from the mean when a sandbox has no material economy;
(6) \emph{Relational Selectivity}: coverage-weighted mean of $1 - H(\text{outgoing targets})/\ln(N-1)$ over actors with $\ge 2$ directed interactions.

\section{Reproducibility, Baselines, and Prompts}
\label{app:repro}

\paragraph{Model and Hyperparameters.}
All live runs use \texttt{deepseek-flash} ($T=0.4$, structured JSON outputs, seed $4262$). Core parameters: perception radius $3$; playbook decay $\gamma = 0.85$ (social weight $0.35$, rolling window $120$); $T_{\text{ALS}}=25$ with base ridge $\lambda_{\text{reg}} = 10^{-3}$; UCB residual decay $\rho_{\text{inv}}=0.90$, grace $n_{\text{grace}}=5$, $z_{\text{ret}}=1.64$, $\tau_{\text{ret}}=0.05$; facility degradation threshold $0.35$; demography $14$ days/round ($\approx 26$ rounds/year) with age-bracket annual mortality $0.0005$ (15--44), $0.003$ (45--59), and $0.012$ (60--74).

\begin{table}[t]
\centering
\footnotesize
\setlength{\tabcolsep}{3.0pt}
\begin{tabular}{@{}p{1.5cm} p{2.5cm} p{2.6cm}@{}}
\toprule
\textbf{Baseline} & \textbf{Original Paper} & \textbf{Our Setup} \\
\midrule
Smallville & 25 agents, 2 days & 6 agents, 48 steps \\
\textsc{GovSim} & 5 fishers, 12 mos & 5 fishers, 12 mos \\
Donor & 12 agents, 10--20g & 12 agents, 8 gens \\
\bottomrule
\end{tabular}
\caption{Reproduction scope vs.\ original papers under the shared \texttt{deepseek-flash} backbone.}
\label{tab:repro_deltas}
\end{table}

\paragraph{Theory-Free System Prompt Excerpt (Translated from Chinese).}
\emph{``You are a resident living in this settlement with traits [personality] and values [values]. You are currently [age] years old, your physical status is [health/100], and you know neighbors only through direct encounters [known relationships]. You observe only nearby tiles, items, and overheard speech within your local view. Choose one grounded action and optional speech based on your needs, household care, and past experience.''} No sociological, economic, or game-theoretic terms appear anywhere in the prompt templates.

\section{Synthetic Recovery and Deterministic Controls}
\label{app:mock}

\paragraph{50-Seed Synthetic Confounded Recovery Details.}
We set ground-truth tactic effects $\theta^* = [+0.60, +0.35, +0.15, -0.05, -0.35, -0.60]$, fix the action-outcome score at $0.5$, and assign $72\%$ anti-correlated partner/context confounding across 100 trials per seed over 50 random seeds using the exact \textsc{OrdersLab} playbook code. Table~\ref{tab:synth_recovery} reports complete mean $\pm$ std results.

\begin{table*}[t]
\centering
\footnotesize
\setlength{\tabcolsep}{7.0pt}
\begin{tabular}{@{}lcccc@{}}
\toprule
\textbf{Estimator (50 Seeds)} & \textbf{RMSE ($\downarrow$)} & \textbf{MAE ($\downarrow$)} & \textbf{Spearman $\rho$ ($\uparrow$)} & \textbf{Top-1 Acc.\ ($\uparrow$)} \\
\midrule
Naive Raw Mean & $0.811 \pm 0.081$ & $0.797 \pm 0.083$ & $-0.585 \pm 0.132$ & $0.0\%$ \\
Recency Mean & $0.881 \pm 0.152$ & $0.807 \pm 0.176$ & $-0.359 \pm 0.392$ & $8.0\%$ \\
\textbf{Additive Ridge ALS} & $\mathbf{0.329 \pm 0.058}$ & $\mathbf{0.304 \pm 0.062}$ & $\mathbf{+0.798 \pm 0.159}$ & $\mathbf{68.0\%}$ \\
\bottomrule
\end{tabular}
\caption{50-seed synthetic confounded parameter recovery (mean $\pm$ std, constant action score $0.5$). Residual UCB pruning achieves $97.0\% \pm 12.0\%$ true retirement on weak tactics vs.\ $11.3\% \pm 17.3\%$ false retirement on strong tactics.}
\label{tab:synth_recovery}
\end{table*}

\paragraph{Deterministic \texttt{MockLLM} Pipeline Controls.}
Table~\ref{tab:mock_controls} reports deterministic \texttt{MockLLM} metapopulation controls verifying pipeline closure without language priors. Even under rule-based decisions, disabling \emph{Proactive Drive} zeroes bilateral trades and emergent order, while near-uniform Price covariance ($+0.0625$ to $+0.0656$) shows that situated LLM bargaining is required to generate heterogeneous strategic adaptation.

\begin{table}[t]
\centering
\footnotesize
\setlength{\tabcolsep}{2.6pt}
\begin{tabular}{@{}lcccc@{}}
\toprule
\textbf{Variant} & \textbf{Ord.} & \textbf{Trd.} & \textbf{Tac.} & \textbf{Price $\Delta$} \\
\midrule
Full ($K_d,S_b$) & 0.2 & 0.5 & 55.2 & $+0.0656$ \\
No-Proactive & 0.0 & 0.0 & 55.0 & $+0.0625$ \\
No-Playbook & 0.2 & 0.5 & 0.0 & $+0.0656$ \\
Full Reset & 0.2 & 0.5 & 0.0 & $+0.0656$ \\
\bottomrule
\end{tabular}
\caption{Deterministic \texttt{MockLLM} metapopulation controls verifying pipeline closure.}
\label{tab:mock_controls}
\end{table}

\end{document}